\documentclass[11pt,a4paper]{article}
\usepackage[margin=26mm,top=23mm,bottom=25mm]{geometry}
\usepackage[T1]{fontenc}
\usepackage{lmodern,amsmath,amssymb,amsthm,microtype}
\usepackage{xcolor}
\usepackage{tikz}
\usepackage[mathlines]{lineno}

\usepackage[hidelinks,pdftitle={Approximating Minimum Vertex Cover in CONGEST}]{hyperref}
\newtheorem{theorem}{Theorem}
\newtheorem*{repeatedmain}{Theorem~\ref*{thm}}
\newtheorem{lemma}[theorem]{Lemma}
\newtheorem*{repeatedreduce}{Lemma~\ref*{reduce}}
\newtheorem*{repeatedpartition}{Lemma~\ref*{partition}}
\newtheorem*{repeatedgather}{Lemma~\ref*{gather}}

\providecommand{\congest}{\textsc{Congest}}
\providecommand{\local}{\textsc{Local}}

\providecommand{\eps}{\varepsilon}
\newcommand{\calP}{\mathcal P}
\usepackage{cite}

\title{A near-linear $(1+\epsilon)$-approximation for MVC in Congest}

\author{Keren Censor-Hillel\\ \small{Technion, Israel}\\\small{\texttt{ckeren@cs.technion.ac.il}}}

\date{}

\begin{document}

\maketitle

\begin{abstract}
Finding a minimum vertex cover in the distributed \congest{} model
requires $\tilde{\Omega}(n^2)$ rounds [Abboud, Censor-Hillel, Khoury
and Paz, TALG 2021]. Fast algorithms are known for a $2$-approximation.
For constant approximation factors strictly below $2$, it was unclear
whether a near-quadratic number of rounds is necessary.

We give a deterministic $(1+\eps)$-approximation algorithm for
minimum vertex cover in \congest{} that runs in $O(n\log(n)/\eps)$
rounds, going below a near-quadratic complexity for any constant approximation factor strictly between
$1$ and $2$.
\end{abstract}

\section{Introduction}
Let $G=(V,E)$ be a simple undirected graph on $n$ vertices. A \emph{vertex
cover} of $G$ is a set of vertices containing at least one endpoint of
every edge. 
Deciding whether $G$ has a vertex cover of size at most a given $k$ is one of Karp's
$21$ NP-complete problems~\cite{DBLP:conf/coco/Karp72}.
A polynomial time $2$-approximation for the unweighted case can be obtained by taking the endpoints of a maximal matching \cite{DBLP:books/fm/GareyJ79}. For the weighted case, a $2$-approximation follows from~\cite{DBLP:journals/mp/NemhauserT75, DBLP:journals/siamcomp/Hochbaum82} and can even be computed in linear
time~\cite{DBLP:journals/jal/Bar-YehudaE81}.
In~\cite{DBLP:conf/stoc/DinurS02}, it is shown that computing
a $1.3606$-approximation is NP-hard. This was later extended to
every constant factor below $\sqrt{2}$~\cite{DBLP:conf/focs/KhotMS18}.
The recent proof of the Unique Games Conjecture~\cite{OpenAI26UGC},
together with the reduction of~\cite{DBLP:journals/jcss/KhotR08},
implies that approximating minimum vertex cover within any constant
factor strictly below $2$ is NP-hard.

We address this problem in the \congest{} model on an $n$-vertex
graph. Each vertex has a unique $O(\log n)$-bit identifier and can
send an $O(\log n)$-bit message to each neighbor in each synchronous
round. Local computation is unrestricted. We assume that the vertices
know $n$ and $\eps$.
Finding a minimum vertex cover requires $\Omega(n^2/\log^2 n)$
rounds~\cite{DBLP:journals/talg/AbboudCKP21}.
A $2$-approximation can be computed deterministically in $O(\log n)$
rounds~\cite{DBLP:conf/wdag/Ben-BasatEKS19}, and any constant-factor
approximation requires $\Omega(\sqrt{\log n/\log\log n})$
rounds~\cite{DBLP:journals/jacm/KuhnMW16}.
It remained open whether one could obtain a constant approximation
factor strictly between $1$ and $2$ on general graphs in
$O(n^{2-\delta})$ rounds for some constant $\delta>0$. 

We show that a $(1+\eps)$ approximation can be obtained within $O(n\log(n)/\eps)$ rounds, deterministically, in the \congest{} model. Formally,
we denote the size of a minimum vertex cover by $\tau(G)$ and prove the following.

\newcommand{\mvcMainTheorem}{%
Let $G=(V,E)$ be a graph on $n$ vertices and let $0<\eps\le 1$.
Then, in $O(n\log(n)/\eps)$ rounds in the \congest{} model,
the vertices of $G$ can deterministically compute a vertex cover
$C\subseteq V$ of size at most $(1+\eps)\tau(G)$, such that each
vertex knows whether it belongs to $C$.
}
\begin{theorem}\label{thm}
\mvcMainTheorem
\end{theorem}

\subsection{Technical overview}
To illustrate our approach, consider gathering all edges of $G$ at
one vertex, which then computes a minimum vertex cover locally.
Suppose that $G$ consists of two cliques of size $n/2$ joined by
a single edge. Sending the edges of one clique across this edge,
one per message, takes $\Theta(n^2)$ rounds. Yet we can compute
a minimum cover of each clique separately and add one endpoint of
the edge joining them. Since every cover must contain at least
$n/2-1$ vertices of each clique, the resulting cover has size at
most $\tau(G)+1$.

For a general graph, we would like to partition the vertices,
compute a minimum cover within each part and add a few vertices
to cover the edges between parts. Since a minimum cover of $G$
covers the edges within every part, we can afford to add
$\eps\tau(G)$ vertices. As $\tau(G)$ may be much smaller than $n$,
we first apply the following consequence of the Nemhauser--Trotter
theorem~\cite{DBLP:journals/mp/NemhauserT75}, which we prove in
Section~\ref{sec:reduce}.

\newcommand{\mvcReductionLemma}{%
Let $G=(V,E)$ be a connected graph on $n$ vertices.
Then, in $O(n\log(n))$ rounds in the \congest{} model,
all vertices of $G$ can deterministically learn a partition
of $V$ into disjoint sets $A,R,Z$ satisfying the following
properties.
\begin{enumerate}
\item Every neighbor of a vertex in $Z$ belongs to $A$.
\item $|R|\le 2\tau(G[R])$.
\item $|A|+\tau(G[R])=\tau(G)$.
\end{enumerate}
}
\newcommand{\restateReductionLemma}{%
  \begin{repeatedreduce}
    \mvcReductionLemma
  \end{repeatedreduce}%
}
\begin{lemma}\label{reduce}
\mvcReductionLemma
\end{lemma}

\noindent 

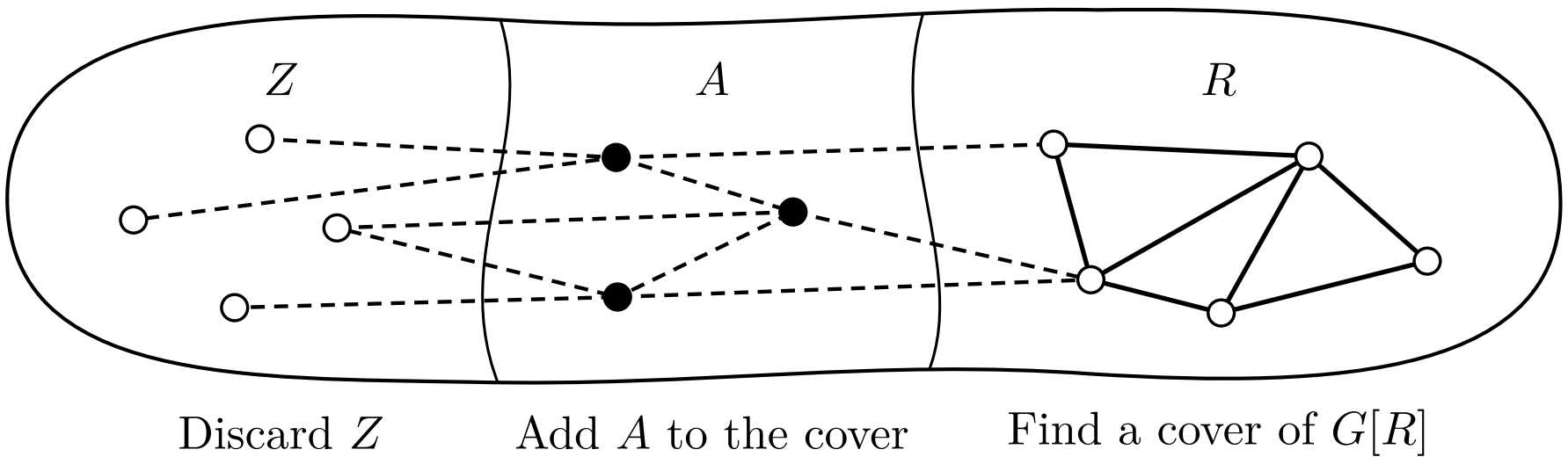
\begin{figure}[htbp]
\centering
\begin{tikzpicture}[
  outline/.style={line width=.78pt,line join=round},
  boundary/.style={line width=.58pt},
  vertex/.style={circle,draw,fill=white,minimum size=5.6pt,
    inner sep=0pt,line width=.65pt},
  covered/.style={line width=.82pt,dash pattern=on 3pt off 2pt},
  remaining/.style={line width=1pt},
  every node/.style={font=\small,inner sep=0pt}
]
% Partition V into Z, A and R.
\def\outlineV{(-5.85,.04)
  .. controls (-5.85,1.42) and (-3.94,1.49) .. (-2.04,1.38)
  .. controls (-.38,1.28) and (1.02,1.49) .. (2.36,1.46)
  .. controls (4.31,1.49) and (5.79,1.30) .. (5.83,.08)
  .. controls (5.90,-1.30) and (4.15,-1.39) .. (2.32,-1.28)
  .. controls (.67,-1.16) and (-.63,-1.38) .. (-2.36,-1.34)
  .. controls (-4.04,-1.31) and (-5.85,-1.36) .. (-5.85,.04)
  -- cycle}
\begin{scope}
  \clip \outlineV;
  \draw[boundary] (-2.25,1.65)
    .. controls (-1.68,.56) and (-2.70,-.41) .. (-2.05,-1.58);
  \draw[boundary] (1.13,1.67)
    .. controls (.58,.52) and (1.61,-.66) .. (.91,-1.56);
\end{scope}
\draw[outline] \outlineV;
\node at (-3.79,.94) {$Z$};
\node at (-.55,.94) {$A$};
\node at (3.26,.94) {$R$};
% A few vertices and edges of each type.
\coordinate (z1) at (-3.95,.49);
\coordinate (z2) at (-4.90,-.12);
\coordinate (z3) at (-3.37,-.18);
\coordinate (z4) at (-4.14,-.78);
\coordinate (a1) at (-1.27,.35);
\coordinate (a2) at (.06,-.06);
\coordinate (a3) at (-1.26,-.70);
\coordinate (r1) at (2.02,.45);
\coordinate (r2) at (2.30,-.57);
\coordinate (r3) at (3.28,-.82);
\coordinate (r4) at (3.94,.36);
\coordinate (r5) at (4.83,-.43);
\draw[covered] (z1)--(a1)--(z2) (a2)--(z3)--(a3)--(z4)
               (a1)--(a2)--(a3)
               (a1)--(r1) (a2)--(r2) (a3)--(r2);
\draw[remaining] (r1)--(r2)--(r3)--(r5)--(r4)--(r1)
                 (r2)--(r4)--(r3);
\foreach \p in {z1,z2,z3,z4,r1,r2,r3,r4,r5}
  \node[vertex] at (\p) {};
\foreach \p in {a1,a2,a3}
  \node[vertex,fill=black] at (\p) {};
\node at (-3.79,-1.72) {Discard $Z$};
\node at (-.55,-1.72) {Add $A$ to the cover};
\node at (3.26,-1.72) {Find a cover of $G[R]$};
\end{tikzpicture}
\caption{A Nemhauser--Trotter partition of $V$. Taking the vertices
of $A$ (in black) covers all dashed edges, including every edge
incident to $Z$. Only the edges of $G[R]$ remain to be covered.}
\label{fig:NT}
\end{figure}

By Lemma~\ref{reduce}, it suffices to compute a vertex cover of $G[R]$
of size at most $\tau(G[R])+\eps|R|/2$. Indeed, adding $A$ to such a
cover gives a vertex cover of $G$, since every neighbor of a vertex
in $Z$ belongs to $A$ (see Figure~\ref{fig:NT}). The size of such a cover is at most
\[
|A|+\tau(G[R])+\eps|R|/2
\le \tau(G)+\eps\tau(G)
= (1+\eps)\tau(G).
\]
In fact, since $|R|\le 2\tau(G[R])$, this additive guarantee also
gives a $(1+\eps)$-approximation for $G[R]$. 
Bar-Yehuda, Hermelin and Rawitz~\cite{DBLP:journals/comgeo/Bar-YehudaHR11}
also use the Nemhauser--Trotter theorem to bound the number of vertices
they can afford to add to a cover. The main takeaway is that \emph{now we are working on a graph whose minimum vertex cover is large compared to the number of its vertices}.
In our setting, expressing the
allowed error as $\eps|R|/2$ has the additional advantage that all
vertices know this quantity without having to compute $\tau(G[R])$.

\paragraph{Our approach.} Write $r=|R|$. Our goal is to find a vertex cover of $G[R]$
of size at most $\tau(G[R])+\eps r/2$. Our approach is to partition $R$,
compute a minimum vertex cover within each part and use at most
$\eps r/2$ additional vertices to cover all edges between parts. 

We mention that Chang~\cite{DBLP:conf/podc/Chang23} for graphs excluding a fixed
minor and Faour and Kuhn~\cite{DBLP:journals/corr/abs-2506-10845}
for trees also compute a minimum vertex cover within each part
and add at most one vertex per edge between parts.
In our general graph setting, there may be many such edges even when a small
set of vertices covers all of them.  Consider a maximal matching among the edges between
parts. Since its edges are disjoint, any cover of the edges between
parts contains at least one vertex per matching edge. By maximality,
taking both endpoints of every matching edge suffices.
We can afford to do so if the matching has at most
$\eps r/4$ edges.

\paragraph{Partitioning $R$.} 
The partitioning works in iterations. In iteration $i$, we maintain an
\emph{auxiliary graph} $J_i$ on the same vertex set $R$, containing a
subset of the edges of $G[R]$. We make sure that all vertices know every edge of $J_i$.
Initially $J_1$ has no edges. We use $J_i$ to compute a partition $\calP_i$ of $R$ and
then find a maximal matching among the edges of $G[R]$ between
parts. The size of this matching determines whether we stop or
use it to construct $J_{i+1}$.

In each iteration $i$, we compute $\calP_i$ from scratch, starting
with $R$ as a single part. We want few edges of $J_i$ between parts
and sufficiently many edges of $J_i[U]$ across every cut of each
part $U$ to gather the edges of $G[U]$ efficiently.
To this end, 
let $L=\lceil\log_2(2n)\rceil$ and $h=\eps/(8L)$. We split a part $U$
into $S$ and $U\setminus S$ whenever $0<|S|\le |U|/2$ and fewer than
$h|S|$ edges of $J_i[U]$ join the two sides. We repeat this until no
such cut remains.

We want at most $\eps r/8$ edges of $J_i$ between parts,
half the threshold of $\eps r/4$ for the matching. This way, if the
matching is too large, replacing the edges of $J_i$ between parts
by the matching increases the number of auxiliary edges by more
than $\eps r/8$.

To verify the bound of $\eps r/8$, we count each edge
of $J_i$ between parts of $\calP_i$ exactly once, at the split
separating its endpoints. At each split, we charge
the crossing edges equally to the vertices of $S$. Each vertex of $S$
is thus charged at most $h$.
Each time a vertex is charged, the size
of its part decreases by at least a factor of two. Thus, each
vertex is charged at most $L$ times in an iteration. Summing
over all $r$ vertices, we obtain that at most $hrL=\eps r/8$
edges of $J_i$ have endpoints in different parts of $\calP_i$.

When we finish splitting parts, for every $U\in\calP_i$ and every
$S\subseteq U$ with $|S|\le |U|/2$, at least $h|S|$ edges of
$J_i[U]$ join $S$ to $U\setminus S$. We later use this property to gather
all edges of $G[U]$ at one vertex in $O(|U|/h)$ rounds.
We therefore choose the largest $h$ for which $hL\le\eps/8$.

This is an expander decomposition of $J_i$ in the sense of
Li and Saranurak~\cite{DBLP:journals/corr/abs-2106-01567},
with unit demand at each vertex.
Known distributed expander decomposition algorithms~\cite{DBLP:conf/focs/ChangS20,DBLP:conf/soda/ChenMGS25}
bound the number of edges between parts in terms of the number
of edges of the graph, which can be much larger than the number
of vertices.
Moreover, even given a decomposition of $G[R]$ with unit
demands, to apply our gathering algorithm the vertices of each
part $U$ would still need to know all the edges of a common
spanning subgraph of $G[U]$ satisfying the above cut condition.
Computing the decomposition of $J_i$ gives us this for free,
since all vertices already know $J_i[U]$.

\paragraph{Updating the auxiliary graph $J_i$.}
Since $J_1$ has no edges, $\calP_1$ consists of singletons. Given
$\calP_i$, we find a maximal matching $M_i$ among \emph{all} edges of
$G[R]$ whose endpoints belong to different parts of $\calP_i$, including
edges absent from $J_i$. 

The size of $M_i$ determines how we proceed.
If $|M_i|\le\eps r/4$, we stop and add the set $B$ of endpoints of $M_i$
to the cover. By maximality, every edge between parts has an endpoint
in $B$, and $|B|=2|M_i|\le\eps r/2$.
If $|M_i|>\eps r/4$, we add no vertices to the cover. We keep the edges
of $J_i$ within the parts and add the edges of $M_i$ to obtain $J_{i+1}$.
Once we construct $J_{i+1}$, we discard both $J_i$ and $\calP_i$.
In particular, $\calP_{i+1}$ need be neither a refinement nor a
coarsening of $\calP_i$.

Faour and Kuhn~\cite[Lemma~11]{DBLP:conf/opodis/FaourK20} also use a
maximal matching to bound the number of vertices they add to the
covers computed within clusters. They first compute a maximal matching
and then find clusters containing both endpoints of most of its edges.
Here, we first compute a partition and then find a maximal matching
among the edges between parts. If this matching is too large for us to
add its endpoints to the cover, we use its edges to compute the next
partition.

Whenever we continue, we gain more than $\eps r/8$
edges. This holds even if some edges of $M_i$ belong to $J_i$,
since we discard them before adding $M_i$. 
Since we will show that $J_i$ has at most $r\log_2 n$ edges, this gives
$O((\log n)/\eps)$ iterations.

Since all vertices know $J_i$, they can compute the same
partition $\calP_i$ locally. To construct $J_{i+1}$, it therefore
suffices for all vertices to learn $M_i$, even if there are
quadratically many edges between parts. We can compute $M_i$
greedily and broadcast its at most $r/2$ edges in $O(n)$ rounds.

For a graph $F$ and $S\subseteq V(F)$, let $c_F(S)$ count the edges
with exactly one endpoint in $S$. We say that $F$ has \emph{edge expansion}
at least $h$ if $c_F(S)\ge h|S|$ whenever $|S|\le |V(F)|/2$.
Let $i$ be the iteration in which we stop. We set $\calP=\calP_i$
and $F_U=J_i[U]$ for each $U\in\calP$. By the splitting criterion,
each $F_U$ has edge expansion at least $h$.

\begin{figure}[htbp]
\centering
\begin{tikzpicture}[
  every node/.style={font=\small,inner sep=0pt},
  outline/.style={line width=.78pt,line join=round},
  boundary/.style={line width=.58pt},
  cut/.style={line width=.8pt,dash pattern=on .8pt off 1.6pt},
  flow/.style={->,>=stealth,line width=.76pt},
  ptv/.style={circle,draw,fill=white,minimum size=5.3pt,line width=.65pt},
  auxiliary/.style={line width=1pt},
  outside/.style={dash pattern=on 3pt off 2pt,line width=.82pt},
  next graph/.style={draw=black!45,line width=1.38pt},
  chosen/.style={next graph,line width=4.15pt},
  new matching edge/.style={chosen,dash pattern=on 5.47pt off 3.19pt,dash phase=4.72pt},
  heading/.style={font=\small\bfseries}
]
% Each outline represents R. The vertex positions are the same throughout.
\def\allR{(-2.02,.06)
  .. controls (-2.02,1.02) and (-1.46,1.29) .. (-.28,1.29)
  .. controls (.85,1.29) and (2.02,1.22) .. (2.02,.17)
  .. controls (2.02,-.91) and (1.48,-1.23) .. (.32,-1.23)
  .. controls (-1.27,-1.23) and (-2.02,-1.14) .. (-2.02,.06) -- cycle}
\def\sideU{(.32,1.52) .. controls (.74,.83) and (.30,.40) .. (.32,.06)
  .. controls (.33,-.42) and (.28,-.75) .. (.51,-1.45)}
\def\acrossU{(-2.17,.23) .. controls (-1.52,-.10) and (-.59,.39) .. (.32,.06)}
\def\acrossRight{(.32,.06) .. controls (.83,-.15) and (1.61,-.17) .. (2.15,.11)}
\foreach \panel/\pos in {1/0,2/8.5}{
  \begin{scope}[xshift=\pos cm,scale=1.14]
    \coordinate (a) at (-1.47,.54);
    \coordinate (b) at (-.14,.54);
    \coordinate (c) at (-1.47,-.41);
    \coordinate (d) at (-.14,-.41);
    \coordinate (e) at (.89,.54);
    \coordinate (f) at (1.60,.37);
    \coordinate (g) at (.88,-.51);
    \coordinate (h) at (1.62,-.33);
    \begin{scope}
      \clip \allR;
      \draw[boundary] \sideU;
      \draw[boundary] \acrossRight;
      \ifnum\panel=1
        \draw[cut] \acrossU;
      \else
        \draw[boundary] \acrossU;
      \fi
    \end{scope}
    \draw[outline] \allR;
    % These three edges are absent from J_{i+1}.
    \draw[auxiliary] (a)--(d);
    \draw[outside] (b)--(e) (e)--(f);
    \ifnum\panel=2
      % Gray indicates membership in J_{i+1}. Dashing still refers to J_i.
      \draw[next graph] (a)--(b) (g)--(h);
      \draw[chosen] (a)--(c);
      \draw[new matching edge] (b)--(d);
    \else
      \draw[auxiliary] (a)--(b) (g)--(h) (a)--(c);
      \draw[outside] (b)--(d);
    \fi
    \foreach \p in {a,b,c,d,e,f,g,h} \node[ptv] at (\p) {};
    \ifnum\panel=2
      \foreach \p in {a,b,c,d} \node[ptv,minimum size=6pt,fill=black] at (\p) {};
    \fi
    % The two parts outside U stay unchanged.
    \node at (1.06,.87) {$U_3$};
    \node at (1.11,-.86) {$U_4$};
    \ifnum\panel=1
      \node[heading] at (0,1.72) {Split a part $U$};
      \node at (-.81,.91) {$S$};
      \node at (-.80,-.81) {$U\setminus S$};
    \else
      \node[heading] at (0,1.72) {The partition $\mathcal P_i$};
      \node at (-.81,.91) {$U_1$};
      \node at (-.80,-.81) {$U_2$};
    \fi
  \end{scope}
}
\node at (4.25,.34) {$c_{J_i[U]}(S)<h|S|$};
\draw[flow] (2.72,0)--(5.78,0);
\end{tikzpicture}
\caption{We show a few vertices and edges of $G[R]$ in an
iteration $i$ in which $|M_i|>\eps r/4$.
The last split replaces $U$ by $U_1=S$ and
$U_2=U\setminus S$, leaving $U_3$ and $U_4$ unchanged.
Solid edges belong to $J_i$, so only two of the three edges
shown crossing the dotted cut contribute to $c_{J_i[U]}(S)$.
The thick edges on the right belong to $M_i$, including the
dashed one. Their endpoints are shown in black.
The edges of $J_{i+1}$ are shown in gray. We delete both solid
edges shown crossing the dotted cut and add back the one in $M_i$.}
\label{fig:partitioning}
\end{figure}
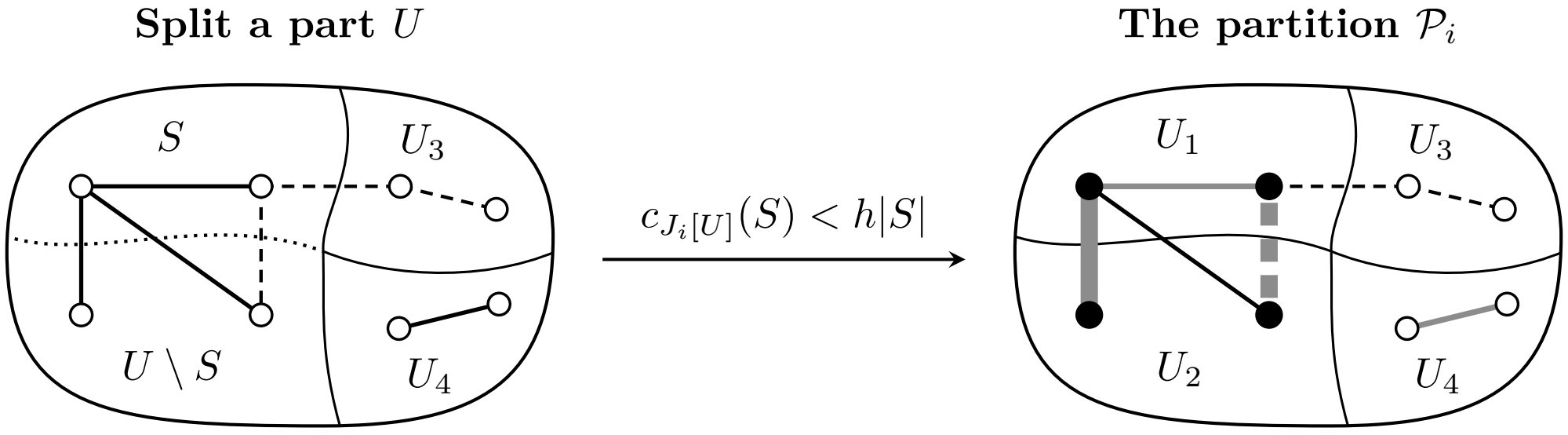

See Figure~\ref{fig:partitioning} for an illustration of the partitioning algorithm. The following lemma summarizes its guarantees. We prove it in Section~\ref{sec:partition}.

\newcommand{\mvcPartitionLemma}{%
Let $G=(V,E)$ be a connected graph on $n$ vertices,
let $R\subseteq V$, and let $0<\eps\le 1$.
Denote $L=\lceil\log_2(2n)\rceil$ and $h=\eps/(8L)$.
Suppose that all vertices of $G$ know $R$.
Then, in $O(nL/\eps)$ rounds in the \congest{} model,
all vertices of $G$ can deterministically learn the following.
\begin{enumerate}
\item A partition $\calP$ of $R$.
\item A set $B\subseteq R$ of size at most $\eps|R|/2$
covering every edge of $G[R]$ whose endpoints belong to
different parts of $\calP$.
\item For each $U\in\calP$, a spanning subgraph $F_U$ of
$G[U]$ of edge expansion at least $h$.
\end{enumerate}
}
\newcommand{\restatePartitionLemma}{%
  \begin{repeatedpartition}
    \mvcPartitionLemma
  \end{repeatedpartition}%
}
\begin{lemma}\label{partition}
\mvcPartitionLemma
\end{lemma}

\paragraph{Gathering the edges within each part of the partition.}
The vertices of each part $U$ use $F_U$ to exchange their degrees
in $G[U]$ and choose a vertex $z$ of maximum degree. Vertex $z$
broadcasts the identifiers of its neighbors in $G[U]$ within $U$.
All vertices of $U$ now know the graph $H$ obtained by adding
these edges to $F_U$.

Each vertex of $U$ other than $z$ prepares one message for each of
its incident edges in $G[U]$. Thus, all vertices of $U$ know how many
messages originate at each vertex, as well as the graph $H$
along which we route these messages. This allows them to
locally compute the same schedule for delivering all messages
to $z$, even before they know all the edges of $G[U]$.

\newcommand{\mvcGatheringLemma}{%
Let $G=(V,E)$ be a graph, let $\emptyset\neq U\subseteq V$,
and let $0<h\le 1$. Suppose that all vertices of $U$ know $U$
and a common spanning subgraph $F_U$ of $G[U]$ of edge expansion
at least $h$. Suppose also that each vertex of $U$ knows
the identifiers of its neighbors in $G[U]$.
Then, in $O(|U|/h)$ rounds in the \congest{} model, the vertices
of $U$ can deterministically choose a vertex $z\in U$ and have
$z$ learn all edges of $G[U]$, using only edges of $G[U]$.
}
\newcommand{\restateGatheringLemma}{%
  \begin{repeatedgather}
    \mvcGatheringLemma
  \end{repeatedgather}%
}
\begin{lemma}\label{gather}
\mvcGatheringLemma
\end{lemma}

The difficulty is that the number of messages to be delivered
can be quadratic in $|U|$. To overcome this, we show that for
every set $S\subseteq U\setminus\{z\}$, the number of messages
originating in $S$ is at most $O(|U|/h)$ times the number of
edges of $H$ leaving $S$. For $|S|\le |U|/2$, this follows directly from the edge
expansion of $F_U$, since fewer than $|U|$ messages originate at
each vertex. For larger $S$, vertex $z$ has at most
$|U\setminus S|\le c_H(S)/h$ neighbors outside $S$ by edge expansion,
and at most $c_H(S)$ in $S$ since we added all its incident edges
to $F_U$. Since $z$ has maximum degree in $G[U]$, at most
$(1+1/h)c_H(S)$ messages originate at each vertex of $S$. We then adapt the proof of Dutta
et al.~\cite{DBLP:conf/soda/DuttaPRSV13}
to show that these bounds on the individual cuts suffice to
guarantee the existence of a single schedule that delivers
all messages to $z$ in $O(|U|/h)$ rounds.
We now combine Lemmas~\ref{reduce}--\ref{gather} to prove our main result.\begin{repeatedmain}
\mvcMainTheorem
\end{repeatedmain}

\begin{proof}[Proof of Theorem~\ref{thm}]
In one preliminary round, each vertex sends its identifier
to all its neighbors. We invoke the Nemhauser-Trotter algorithm
given by Lemma~\ref{reduce} to obtain a partition $\{A,Z,R\}$ of $V$. We then invoke 
the partitioning algorithm in Lemma~\ref{partition} for $R$ to obtain $\calP$, $B$ and the graphs $F_U$. Since all vertices know $\calP$, each vertex of a part $U$
can now identify its neighbors in $G[U]$. We apply Lemma~\ref{gather} in parallel to the disjoint parts
$U\in\calP$. The vertex that learns $G[U]$ computes a minimum
vertex cover $C_U$ by exhaustive search and broadcasts the
identifiers of the vertices of $C_U$ within $U$.
The set $C=A\cup B\cup\bigcup_{U\in\calP} C_U$ covers $G$.
Indeed, $A$ covers every edge outside $G[R]$, $B$ covers the edges
between parts and each $C_U$ covers the edges within $U$. Each vertex knows whether it belongs to $C$, since it knows
$A$ and $B$ and, if it belongs to $R$, also the cover of its own part. 
Let $C^*$ be a minimum vertex cover of $G[R]$. For each part $U$,
$C^*\cap U$ covers $G[U]$, so $|C_U|\le |C^*\cap U|$.
Summing over all parts gives
\begin{linenomath*}
\[
 {|C|\le |A|+|B|}+\sum_{U\in\calP}|C_U|
 \le |A|+\eps |R|/2+\tau(G[R])\le(1+\eps)\tau(G).
\]
\end{linenomath*}
Lemmas~\ref{reduce} and~\ref{partition} take $O(n\log n)$ and
$O(nL/\eps)$ rounds, respectively. Gathering takes $O(n/h)$ rounds
in parallel over all parts. Pipelining each broadcast over a
spanning tree of $F_U$ takes $O(|U|)$ rounds. Since $h=\eps/(8L)$
and $L=\lceil\log_2(2n)\rceil$, the total is $O(n\log n/\eps)$ rounds.
\end{proof}

In the following sections, we prove Lemmas~\ref{reduce}--\ref{gather}.
In $O(n)$ rounds, we elect the vertex of minimum identifier and
construct a breadth-first search (BFS) tree rooted at
this vertex. By pipelining a convergecast of the identifiers followed
by a broadcast, all vertices learn all identifiers in $O(n)$ rounds.
We break ties consistently using the identifier order.

\subsection{Related work}

In \congest{}, deciding whether a graph has a vertex cover of a given
size requires $\Omega(n^2/\log^2 n)$ rounds, due to Abboud et al.~\cite{DBLP:journals/talg/AbboudCKP21}.
Even on graphs of maximum degree $5$ and logarithmic diameter, computing
a minimum vertex cover requires $\Omega(n/\log^2 n)$
rounds, by Bachrach et al.~\cite{DBLP:conf/podc/BachrachCDELP19}.
Let $\tau=\tau(G)\ge 1$ be the size of a minimum vertex cover.
Ben-Basat, Kawarabayashi and Schwartzman~\cite{DBLP:conf/wdag/Ben-BasatKS19}
give a deterministic $(2-1/\sqrt{\tau})$-approximation
in $O(\tau\log\tau)$ rounds and a deterministic
$(1+\eps)$-approximation in $O(\tau^2)$ rounds for fixed $\eps>0$.
Dufoulon et al.~\cite{DBLP:conf/innovations/DufoulonPPP024} give a
deterministic $(1+\eps)$-approximation using $\widetilde{O}(n^2/\eps)$
messages and polynomially many rounds.

Let $\Delta$ be the maximum degree of $G$. For unweighted vertex
cover, deterministic $2$-approximations are known with round bounds
of $O(\log^4 n)$~\cite{DBLP:journals/siamdm/HanckowiakKP01},
$O(\Delta+\log^* n)$~\cite{DBLP:journals/dc/PanconesiR01} and
$O(\Delta^2)$~\cite{DBLP:conf/wdag/AstrandFPRSU09}.
Polishchuk and Suomela~\cite{DBLP:journals/ipl/PolishchukS09} give a
deterministic $3$-approximation in $2\Delta+1$ rounds.
Randomized algorithms give a $2$-approximation in $O(\log n)$
expected rounds~\cite{DBLP:journals/ipl/IsraelI86} and in
$O(\log\Delta+(\log\log n)^3)$ rounds with high
probability~\cite{DBLP:journals/jacm/BarenboimEPS16,DBLP:journals/dc/Fischer20}.

For polynomially bounded positive integer weights, randomized
$2$-approximations take $O(\log n)$ rounds in
expectation~\cite{DBLP:journals/talg/GrandoniKP08,DBLP:conf/podc/KoufogiannakisY09}.
Deterministic $2$-approximations are known in
$O(\log^2 n)$~\cite{DBLP:journals/jal/KhullerVY94},
$O(\log n\log\Delta/(\log\log\Delta)^2)$~\cite{DBLP:conf/sirocco/Ben-BasatEKS18}
and $O(\log n)$ rounds~\cite{DBLP:conf/wdag/Ben-BasatEKS19}.
For a $(2+\eps)$-approximation, Kuhn, Moscibroda and
Wattenhofer~\cite{DBLP:conf/soda/KuhnMW06} give a deterministic bound
of $O(\eps^{-4}\log\Delta)$ rounds for unweighted graphs.
Bar-Yehuda, Censor-Hillel and Schwartzman~\cite{DBLP:journals/jacm/Bar-YehudaCS17}
give a deterministic $(2+\eps)$-approximation for weighted graphs in
$O(\log\Delta/(\eps\log\log\Delta))$ rounds.

On bipartite graphs, Faour and Kuhn~\cite{DBLP:conf/opodis/FaourK20}
give a deterministic $(1+\eps)$-approximation in
$\mathrm{poly}(\log n/\eps)$ rounds. Faour, Fuchs and
Kuhn~\cite{DBLP:conf/opodis/FaourFK21} obtain the same guarantee for
weighted bipartite graphs and a $(2-1/a+\eps)$-approximation for
weighted graphs of arboricity $a$ in the same number of rounds.
On graphs excluding a fixed minor,
Chang~\cite{DBLP:conf/podc/Chang23} gives a deterministic
$(1+\eps)$-approximation in $O(\log^* n)$ rounds for fixed $\eps>0$.

Even in \local{}, any constant-factor approximation requires
$\Omega(\log\Delta/\log\log\Delta)$ rounds~\cite{DBLP:journals/jacm/KuhnMW16},
and a $(2-\delta)$-approximation requires $\Omega(\log n)$ rounds
for every fixed $0<\delta<1$~\cite{DBLP:journals/tcs/ParnasR07,DBLP:journals/dc/GoosS14}.
For a $(1+\eps)$-approximation, Faour, Fuchs and
Kuhn~\cite{DBLP:conf/opodis/FaourFK21} show an $\Omega(\log(n)/\eps)$
lower bound even on bipartite graphs of maximum degree $3$, whenever
$n^{-1/2}\le\eps\le\eps_0$ for some constant $\eps_0>0$.
In \local{}, the general framework of Ghaffari, Kuhn and
Maus~\cite{PI:SLOCAL17} for approximating packing and covering
integer linear programs gives a randomized $(1+\eps)$-approximation
for minimum vertex cover on general graphs in $O(\log^3 n/\eps)$
rounds with high probability. Using the deterministic network
decomposition of Rozho{\v{n}} and Ghaffari~\cite{DBLP:conf/stoc/RozhonG20},
this can also be implemented
deterministically in $\mathrm{poly}(\log n/\eps)$ rounds.

\subsection{Discussion}
For every fixed $0<\eps<1$, our algorithm computes a
$(1+\eps)$-approximation for minimum vertex cover in a near-linear
number of rounds in \congest{}. Can we obtain the same approximation
in $o(n)$ rounds? Can we prove a lower bound that prevents this? 

Additional optimization problems, such as minimum dominating set and maximum independent set, are known to have near-quadratic lower bounds in \congest{} for exact solutions \cite{DBLP:conf/podc/BachrachCDELP19, DBLP:journals/talg/AbboudCKP21}. For each of these problems, what is the best approximation
ratio achievable in a near-linear number of rounds in \congest{}?

\paragraph{AI statement.}
Using the Nemhauser--Trotter theorem to reduce the problem to a
graph whose minimum vertex cover is large compared to its number
of vertices is not new. However, it was not known how to exploit
this reduction to obtain a $(1+\eps)$-approximation on general graphs in a nearly
linear number of rounds in \congest{}.
Over the past few months, I made multiple attempts with earlier
models at solving this problem.
Eventually, ChatGPT Astra 6.3 came up with the missing ingredient,
namely, how to obtain the required partition using a sequence of
auxiliary graphs.
In subsequent interactions with the model, I considerably
simplified the construction and its analysis, and completely
revised the write-up, including tracing the mathematical and
algorithmic origins of the techniques used in the paper.

\section{The Nemhauser-Trotter algorithm}
\label{sec:reduce}

For completeness, we show how to compute the partition of
Lemma~\ref{reduce} in the \congest{} model. 

Our proof of the structural properties in Lemma~\ref{reduce} follows
Bar-Yehuda and Even~\cite[Appendix]{BarYehudaEven1985}.
For the distributed implementation, we use the same simulation
as Faour, Fuchs and Kuhn~\cite[Lemma~11 and proof of Theorem~2]{DBLP:conf/opodis/FaourFK21}, in which
each vertex simulates its two copies in a bipartite graph.
Here we need a minimum vertex cover of this graph, since we will use
the fact that exchanging vertices in the cover cannot reduce its size.

\restateReductionLemma

\begin{proof}[Proof of Lemma~\ref{reduce}]
We imagine a bipartite graph $G'$ obtained by making two copies $v_\ell,v_r$ of each vertex $v$ in $G$, and for every edge $\{u,v\}$ in $G$ we put the edges
$\{u_\ell, v_r\}$ and $\{v_\ell, u_r\}$ in $G'$. We compute a minimum vertex cover $D$ of $G'$ using the algorithm of Faour and Kuhn~\cite[Theorem~1]{DBLP:conf/opodis/FaourK20} in $O(n\log(n))$ rounds.
Even though $G$ is connected, $G'$ may be disconnected (e.g., if $G$ is a graph with two vertices and an edge between them). We run the
algorithm in parallel on the connected components of $G'$. Each vertex of
$G$ simulates both of its copies, appending one bit to its identifier
to distinguish them. Since each edge of $G$ simulates two edges of
$G'$, each round on $G'$ takes at most two rounds on $G$.

Let $A,R,Z$ consist of the vertices of $G$ with two, one and zero copies in $D$,
respectively. Using the BFS tree, all vertices learn the set to which
each vertex belongs in $O(n)$ additional rounds. This completes the description of the 
algorithm. We now prove that the resulting partition has the three
required properties.

For Item~(1), let $v\in Z$ and let $u$ be a neighbor of $v$ in $G$.
Since neither copy of $v$ belongs to $D$, the only way for $D$ to
cover both $\{u_\ell,v_r\}$ and $\{v_\ell,u_r\}$ is to contain
both copies of $u$. Thus $u\in A$.

For Item~(2), let $C_R$ be a minimum vertex cover of $G[R]$.
By Item~(1), $A\cup C_R$ covers $G$. Taking both copies of every
vertex of $A\cup C_R$ therefore gives a vertex cover of $G'$.
Indeed, for each edge $\{u,v\}$ of $G$, taking both copies of
either endpoint covers both $\{u_\ell,v_r\}$ and $\{v_\ell,u_r\}$.
Since $D$ contains two copies of each vertex of $A$ and one of
each vertex of $R$, the optimality of $D$ gives
\[
  2|A|+|R|=|D|\le 2|A|+2|C_R|.
\]
Subtracting $2|A|$ gives $|R|\le 2\tau(G[R])$.

It remains to prove Item~(3), namely
$|A|+\tau(G[R])=\tau(G)$.
Let $C$ be a minimum vertex cover of $G$. By Item~(1), the set
$A\cup(C\cap R)$ is also a vertex cover of $G$, since every edge
that is not incident to $A$ has both endpoints in $R$. To obtain
this cover from $C$, we add the vertices of $A\setminus C$ and remove
the vertices of $Z\cap C$. To show that the resulting cover is also
a minimum vertex cover of $G$, it suffices to show that we add at
most as many vertices as we remove, i.e., that
$|A\setminus C|\le |Z\cap C|$.

To prove this inequality, we modify $D$ as follows. First, for each
vertex of $R$, we replace its chosen copy by its left copy. This
preserves the size of $D$ and leaves us with a vertex cover of $G'$,
since both edges corresponding to each edge of $G[R]$ are covered
by the left copies of its endpoints, and both copies of each vertex
of $A$ remain chosen. We then remove the right copies of all vertices
of $A\setminus C$ and add the left copies of all vertices of $Z\cap C$.
Denote the resulting set by $D'$.

To see that $D'$ covers $G'$, consider a right copy $v_r$ that we
removed in the last step. Every neighbor $u$ of $v$ in $G$ belongs
to $C$, since $v\notin C$. If $u\in A\cup R$, then its left copy
was already chosen, and if $u\in Z$, then we just added its left
copy. Thus every edge incident to $v_r$ is covered by $D'$.
Since $D$ is a minimum vertex cover of $G'$, we have
$|D|\le |D'|=|D|-|A\setminus C|+|Z\cap C|$, giving the desired inequality.
Since $C\cap R$ is a vertex cover of $G[R]$, we obtain
\[
|A|+\tau(G[R])
\le |A|+|C\cap R|
= |C|+|A\setminus C|-|Z\cap C|
\le |C|=\tau(G).
\]
The reverse inequality follows since $A$ together with any vertex
cover of $G[R]$ covers $G$, giving the equality in Item~(3).
\end{proof}

\section{The Partitioning Algorithm}
\label{sec:partition}

In this section we present the partitioning algorithm and prove Lemma \ref{partition}.
We first show how to compute a partition that discards few
auxiliary edges. We then show why we eventually find a small
maximal matching among the original edges between parts.

\restatePartitionLemma

\begin{proof}[Proof of Lemma~\ref{partition}]
If $R=\emptyset$, we return the empty partition and $B=\emptyset$.
We henceforth consider $R\neq\emptyset$.
Recall that $r=|R|$, $L=\lceil\log_2(2n)\rceil$ and $h=\eps/(8L)$.

In each iteration we compute a partition $\calP_i$ of $R$ as
required in Item~(1), and for each part $U\in\calP_i$ we compute
a spanning subgraph of $G[U]$ satisfying Item~(3). It thus remains
to find an iteration in which we can also satisfy Item~(2) for
the resulting partition. To this end, we would like to cover the
edges between parts by taking all endpoints of a maximal matching
among these edges. We show that within $T=\lceil 8L/\eps\rceil$
iterations we find such a matching with at most $\eps r/4$ edges,
allowing us to take all its endpoints at a cost of at most
$\eps r/2$ vertices.

\paragraph{Computing the partition.}
At the beginning of iteration $i$, all vertices know the auxiliary
graph $J_i$, which is a spanning subgraph of $G[R]$. Initially,
$J_1$ has no edges. We compute $\calP_i$
from scratch, starting with $R$ as a single part.

For a fixed $J_i$, we wish to partition its vertices so that few edges
join different parts and the graph induced by each part has edge
expansion at least $h$. This is an expander decomposition in the sense
of Li and Saranurak~\cite{DBLP:journals/corr/abs-2106-01567}, where
each vertex has unit demand, meaning that we measure the size of each
side of a cut by the number of its vertices.

Recall that for a graph $F$ and $S\subseteq V(F)$, the value $c_F(S)$ is the number of edges
with exactly one endpoint in $S$.
Whenever a part $U$ has a
nonempty set $S$ with $|S|\le |U|/2$ and $c_{J_i[U]}(S)<h|S|$, we split $U$
into $S$ and $U\setminus S$. We repeat this until no such cut remains.
All vertices know $J_i$ and use the same ordering of the cuts,
determined by the vertex identifiers. Hence, they can all compute
the same partition $\calP_i$ locally by enumerating the cuts in this order.

We delete from $J_i$ the edges between parts, leaving a graph $F_i$.
For each $U\in\calP_i$, we have $F_i[U]=J_i[U]$, which is a
spanning subgraph of $G[U]$. Moreover, this graph has edge
expansion at least $h$, since otherwise there would still be
a cut along which we could split $U$. Thus, for the partition
$\calP_i$ computed in Item~(1), we can satisfy Item~(3) by
setting $F_U=F_i[U]$ for every $U\in\calP_i$.

To bound the number of edges we delete, we count each such edge
exactly once, at the split separating its endpoints. By the splitting
criterion, at the split of $U$ into $S$ and $U\setminus S$ we count
fewer than $h|S|$ edges.  We charge these edges equally to the vertices of $S$,
so that each receives a charge of at most $h$. Since $S$ is the smaller
side of the split, each time a vertex is charged, its part shrinks by
at least a factor of two. Thus each vertex is charged at most $L$ times.
Summing over all $r$ vertices, we obtain that at most $hrL=\eps r/8$
edges are deleted.

\paragraph{Covering the edges between parts.}
The vertices then find a maximal matching $M_i$ among
\emph{all edges of $G[R]$} crossing $\calP_i$, including those that
do not belong to $J_i$. We do this na\"ively, by processing the vertices of $R$ in increasing
order of their identifiers. When it is the turn of an unmatched vertex,
it chooses the unmatched neighbor of smallest identifier in a
different part, if one exists, and informs it of its choice. Both vertices then announce
to all their neighbors that they are matched. This takes $O(1)$ rounds
per vertex and hence $O(n)$ rounds in total. To see that $M_i$ is
maximal, observe that when a vertex remains unmatched after its turn,
each of its neighbors in a different part is already matched.

We use a BFS tree of $G$ 
to have all vertices learn $M_i$. For each edge of $M_i$, the endpoint with the
smaller identifier sends both identifiers to the root, which
broadcasts the list of edges. Since there are at most $r/2$ such
edges, this takes $O(n)$ rounds by pipelining.

If $|M_i|\le\eps r/4$, we stop and let $B$ be the set of endpoints
of the edges of $M_i$. We claim that $B$ satisfies Item~(2).
Indeed, since $M_i$ is a matching, we have
$|B|=2|M_i|\le\eps r/2$. To see that $B$ covers every edge of
$G[R]$ between parts of $\calP_i$, suppose that some such edge
$\{u,v\}$ has neither endpoint in $B$. Then both $u$ and $v$ are
unmatched, and hence we could add $\{u,v\}$ to $M_i$, contradicting
its maximality. We thus return $\calP=\calP_i$, the set $B$, and
$F_U=F_i[U]$ for every $U\in\calP$.

Otherwise, if $|M_i|>\eps r/4$, we set 
$E(J_{i+1})=E(F_i)\cup M_i$.
All vertices can compute
$J_{i+1}$ locally, since they know both $F_i$ and $M_i$.
This completes the description of the algorithm.

We have shown
that whenever the algorithm stops, all vertices know a partition
$\calP$, a set $B$, and graphs $F_U$ satisfying Items~(1)--(3)
of Lemma~\ref{partition}. Since each iteration takes $O(n)$
rounds, it remains to show that the algorithm stops within
$T=\lceil 8L/\eps\rceil$ iterations. That is, we need to show
that there exists some $i\le T$ for which $|M_i|\le\eps r/4$.

\paragraph{Why a small matching must occur.} We first bound the increase in the number of auxiliary edges in
each iteration in which we continue. We then bound the number of
edges that any auxiliary graph can have.
Whenever we continue, we delete at most $\eps r/8$ edges from
$J_i$ to obtain $F_i$ and add more than $\eps r/4$ edges of $M_i$.
Since every edge of $M_i$ joins different parts, it is absent from
$F_i$, even if it was just deleted from $J_i$. Thus,
\begin{linenomath*}
\[
  |E(J_{i+1})|=|E(F_i)|+|M_i|
  > |E(J_i)|-\eps r/8+\eps r/4
  = |E(J_i)|+\eps r/8.
\]
\end{linenomath*}
Since $J_1$ has no edges, if we did not stop in the first $T$
iterations, we would have $|E(J_{T+1})|>T\eps r/8\ge rL$. It thus suffices to show that $J_i$ always
has at most $rL$ edges.

To count the edges we keep from $J_i$, we need a bound on the
number of edges within each part in terms of its size. Since the parts
may change in every iteration, we prove the following stronger claim
by induction on $i$. For every nonempty $W\subseteq R$, we have
\begin{linenomath*}
\[
    |E(J_i[W])|\le |W|\log_2|W|.
\]
\end{linenomath*}
The claim holds for $J_1$ since it has no edges. Assume that the
claim holds for $J_i$ and that we continue to iteration $i+1$.
Fix any nonempty set $W\subseteq R$. We count
the edges of $J_{i+1}[W]$ by distributing a charge of one unit
per edge among the vertices of $W$. Our goal is to show that
each vertex receives a total charge of at most $\log_2|W|$.

Consider first the edges we keep from $J_i$. Recall that we
keep precisely those edges whose endpoints belong to the same
part of $\calP_i$. Thus, to count the edges we keep within $W$,
we consider the partition of $W$ induced by $\calP_i$, namely,
the collection of all nonempty intersections $X=W\cap U$,
for $U\in\calP_i$. Since the induction hypothesis holds for every
nonempty subset of $R$, we may apply it to each such $X$ and obtain
that $J_i[X]$ has at most $|X|\log_2|X|$ edges. Charging
these edges equally to the vertices of $X$ gives each vertex
a charge of at most $\log_2|X|$.

It remains to account for the edges of $M_i$ with both endpoints
in $W$. Since every edge of $M_i$ joins different parts of
$\calP_i$, each such edge joins two distinct intersections.
We charge it to its endpoint in the smaller of the two
intersections, breaking ties arbitrarily.

Since $M_i$ is a matching, each vertex receives at most one
additional unit of charge. As the two intersections are disjoint
subsets of $W$, the endpoint we charge belongs to an intersection
$X$ of size at most $|W|/2$. Hence, its total charge is at most
\[
    \log_2|X|+1\le \log_2(|W|/2)+1=\log_2|W|.
\]
Vertices that do not receive an additional charge are also
charged at most $\log_2|W|$, since $X\subseteq W$.
Summing over all vertices of $W$ gives
$|E(J_{i+1}[W])|\le |W|\log_2|W|$, completing the induction.

Taking $W=R$ gives $|E(J_i)|\le r\log_2 r\le rL$, as desired.
Thus, the algorithm stops within $T$ iterations. Since each
iteration takes $O(n)$ rounds, the total round complexity is
$O(nT)=O(nL/\eps)$.
\end{proof}

\section{The Gathering Algorithm}
\label{sec:gather}
\setlength{\abovedisplayskip}{6pt}
\setlength{\belowdisplayskip}{6pt}

By Lemma~\ref{partition}, all vertices of a part $U$ know $F_U$.
We show how they can use $F_U$ to agree on a schedule for gathering
the edges of $G[U]$ at one vertex before they know all these edges.

\restateGatheringLemma

\begin{proof}[Proof of Lemma~\ref{gather}]
Let $s=|U|$. If $s=1$, $z$ is the only vertex of $U$ and we are done. Otherwise, each $v\in U$ knows the identifiers
of its neighbors in $G[U]$ and hence its degree $d_v$ in $G[U]$.

\paragraph{Choosing $z$.}
Since $F_U$ has positive edge expansion, it is connected. All vertices
of $U$ know $F_U$, so they can locally compute the same spanning tree
of $F_U$ rooted at the vertex of smallest identifier. We collect the pairs $(v,d_v)$
at the root and broadcast them over the tree in $O(s)$ rounds by
pipelining. We choose $z$ to have maximum degree in $G[U]$, breaking
ties by identifier. Since $F_U$ may contain only a few of the edges
incident to $z$, we have $z$ broadcast the identifiers of its neighbors
in $G[U]$ over the tree in another $O(s)$ rounds. All vertices of $U$
now know the graph $H$ obtained by adding these edges to $F_U$.

Each vertex $v\ne z$ prepares one message for each edge $\{u,v\}$
of $G[U]$ incident to it. The message contains the identifiers of
$u$ and $v$. By allowing both endpoints to report the same edge,
we ensure that every vertex knows how many messages originate at
each $v\ne z$, namely $d_v$, even if it does not know which edges
they describe.

\paragraph{The number of messages crossing a cut.}
We route the messages along the edges of $H$, allowing one message
in each direction along each edge per round. For
$S\subseteq U\setminus\{z\}$, let $d(S)=\sum_{v\in S}d_v$ and let
$c_H(S)$ be the number of edges of $H$ with exactly one endpoint
in $S$. All $d(S)$ messages originating in $S$ must leave $S$ to
reach $z$, and at most $c_H(S)$ can do so in one round. Let $K$
be the smallest positive integer such that
\begin{linenomath*}
\begin{equation}\label{cut}
 d(S)\le K\cdot c_H(S)\qquad\text{for every }S\subseteq U\setminus\{z\}.
\end{equation}
\end{linenomath*}
Thus, any schedule that delivers these messages separately to $z$
over $H$ requires at least $K$ rounds. We first show that
$K\le\lceil 2s/h\rceil$. We then show that $K+s$ rounds suffice.

Fix a set $S\subseteq U\setminus\{z\}$. Since $z$ has maximum degree
in $G[U]$, we have $d(S)\le |S|\cdot d_z$. To bound $d_z$, consider
the neighbors of $z$ on each side of the cut $(S,U\setminus S)$.
Each neighbor of $z$ in $S$ contributes a distinct edge to the cut
in $H$, since we added all edges incident to $z$ to $F_U$. Hence,
$z$ has at most $c_H(S)$ neighbors in $S$ and at most
$|U\setminus S|-1$ neighbors in $U\setminus S$. It follows that
\begin{linenomath*}
\[
 d(S)\le |S|\cdot d_z
 \le |S|\cdot c_H(S)+|S|\cdot |U\setminus S|.
\]
\end{linenomath*}
To bound the second term, we apply the definition of edge expansion
in $F_U$ to the smaller of $S$ and $U\setminus S$. Since $H$ contains
$F_U$, we have
\begin{linenomath*}
\[
 c_H(S)\ge c_{F_U}(S)\ge h\cdot\min\{|S|,|U\setminus S|\}.
\]
\end{linenomath*}
The larger of the two sets has size at most $s$, so
$|S|\cdot|U\setminus S|\le s\cdot c_H(S)/h$.
Thus, $d(S)\le (s+s/h)c_H(S)\le (2s/h)c_H(S)$, where the last
inequality follows from $h\le 1$. This gives $K\le\lceil 2s/h\rceil$.

\paragraph{Constructing a single schedule.}
So far we have considered each cut separately. We now show that
there is a single schedule that delivers all $m=\sum_{v\ne z}d_v$
messages to $z$ in $q=K+s$ rounds.

To this end, we adapt the proof of Dutta et al.%
~\cite{DBLP:conf/soda/DuttaPRSV13},
who show that $m$ messages originating at arbitrary vertices of
a connected graph on $s$ vertices can be gathered at any given
vertex in $s+m$ rounds. In fact, their result holds even when
the communication graph changes from round to round, provided
that it is connected in every round and that the entire sequence
of communication graphs is known in advance.
In our setting, $m$ can be quadratic in $s$. We show how to
use the additional information that we have about the sizes of
the cuts in $H$, given by Inequality~\eqref{cut}, to replace $m$ in their
round complexity by $K$.

We construct the \emph{evolution graph} of~\cite{DBLP:conf/soda/DuttaPRSV13},
specialized to our setting in which the communication graph is
$H$ in every round. This is a directed multigraph with $q+1$ layers,
numbered $0,\ldots,q$, each containing a copy of $U$. We denote
the copy of $v$ in layer $t$ by $(v,t)$, representing vertex $v$
after $t$ rounds. For each $0\le t<q$, we add two types of arcs.
\begin{enumerate}
\item For each edge $\{u,v\}$ of $H$, we add an arc from $(u,t)$
to $(v,t+1)$ and an arc from $(v,t)$ to $(u,t+1)$.
These arcs correspond to sending a message along $\{u,v\}$
in either direction in round $t+1$.
\item For each vertex $v\in U$, we add $m$ parallel arcs from
$(v,t)$ to $(v,t+1)$. These arcs correspond to keeping messages
at $v$ during round $t+1$.
\end{enumerate}
In~\cite{DBLP:conf/soda/DuttaPRSV13}, a single arc of infinite capacity is used for the
second type of arcs. Since we have only $m$ messages, we can
replace it by $m$ parallel arcs, which allows us to work with
arc-disjoint paths throughout.
We add a source
$x$ and, for each $v\ne z$, we add $d_v$ parallel arcs from $x$
to $(v,0)$, one for each message originating at $v$. The sink
is $(z,q)$.

It suffices to find $m$ arc-disjoint paths from $x$ to $(z,q)$.
Indeed, since there are exactly $m$ arcs leaving $x$, each of
them belongs to one of these paths. Thus, we have a path for
each message, describing in each round whether the message
stays at its current vertex or is sent to a neighbor.
Since there is only one arc corresponding to each direction
of each edge of $H$ in each round, no two messages are sent
along the same edge in the same direction in the same round.

By the directed arc version of Menger's theorem%
~\cite{BangJensenGutin09}, it suffices to
show that at least $m$ arcs leave every set $X$ of vertices
of the evolution graph that contains $x$ and does not contain
$(z,q)$.

Fix such a set $X$. For each $0\le t\le q$, let
$S_t=\{v\in U:(v,t)\in X\}$. If an arc from $(v,t)$ to
$(v,t+1)$ leaves $X$, then so do all $m$ parallel arcs and
we are done. Otherwise, whenever $(v,t)\in X$, we also have
$(v,t+1)\in X$. Hence,
\begin{linenomath*}
\[
 S_0\subseteq S_1\subseteq\cdots\subseteq S_q
 \subseteq U\setminus\{z\},
\]
\end{linenomath*}
where the last inclusion follows from $(z,q)\notin X$.

We first count the arcs leaving $X$ whose tail is $x$.
Of the $m$ arcs leaving $x$, exactly $d(S_0)$ have their
other endpoint in $X$, one for each message originating in
$S_0$. Thus, we have already counted $m-d(S_0)$ arcs leaving
$X$. If $S_0$ is empty we are done. Otherwise, it remains to
show that at least $d(S_0)$ arcs between consecutive layers
leave $X$.

Following the proof of~\cite{DBLP:conf/soda/DuttaPRSV13},
we consider only rounds $t+1$ for which $S_t=S_{t+1}$. To see why, suppose that an edge $\{u,v\}$ of $H$
has $u\in S_t$ and $v\in S_{t+1}\setminus S_t$. This edge leaves
$S_t$, but the arc from $(u,t)$ to $(v,t+1)$ does not leave $X$,
since both its endpoints belong to $X$. 

Each time $S_t\subsetneq S_{t+1}$, at least one vertex joins
the set and remains in it from then on. Since $z$ never joins
the set, this can happen at most $s-1$ times. Thus, in at
least $K$ of the $K+s$ rounds we have $S_t=S_{t+1}$.
Fix such a round. Since $S_t=S_{t+1}$, each edge of $H$
between $S_t$ and $U\setminus S_t$ contributes one arc
leaving $X$, from its endpoint in $S_t$ in layer $t$ to its
other endpoint in layer $t+1$.

This is where our proof differs from that of~\cite{DBLP:conf/soda/DuttaPRSV13}.
They use the connectivity of the communication graph in each
round to guarantee that there is at least one such arc.
Hence, allowing $s+m$ rounds guarantees at least $m$ rounds
in which they can count one arc each.
We obtain a bound on the number of such arcs that depends
on the number of messages originating in $S_0$.
Indeed, since $S_0\subseteq S_t\subseteq U\setminus\{z\}$,
applying Inequality~\eqref{cut} to $S_t$ gives
\begin{linenomath*}
\[
 c_H(S_t)\ge \frac{d(S_t)}{K}
 \ge \frac{d(S_0)}{K}.
\]
\end{linenomath*}
Thus, it suffices for us to have $K$ such rounds.
Since the arcs corresponding to different rounds are distinct,
in total we have at least
\begin{linenomath*}
\[
 m-d(S_0)+K\cdot\frac{d(S_0)}{K}=m
\]
\end{linenomath*}
arcs leaving $X$, as desired.

It remains to explain how the vertices agree on the schedule.
Since all vertices of $U$ know $H$ and all the degrees $d_v$,
they can compute $K$ locally by considering all sets
in Inequality~\eqref{cut}. In particular, they need not know $h$.
They can therefore all construct the same evolution graph.
Since local computation is unrestricted, they can find the
same collection of $m$ arc-disjoint paths by exhaustive search,
breaking ties consistently using the vertex identifiers,
the layer numbers and the indices of parallel arcs.

Each vertex $v\ne z$ assigns its messages to the $d_v$ paths
starting with the arcs from $x$ to $(v,0)$, in order of
neighbor identifier. When a vertex receives a message,
the identity of the sender and the round number uniquely determine the arc of the evolution graph
along which it was sent. Since this arc belongs to only one
of the paths, the vertex knows when and to whom to forward
the message. Thus, each message consists of just two identifiers
and fits in $O(\log n)$ bits.

Vertex $z$ discards duplicate reports and learns all edges
of $G[U]$. Including the initial exchange of information,
the total number of rounds is
$O(s+q)=O(s+K)=O(s/h)$.
\end{proof}

\paragraph{Prior work related to Lemma~\ref{gather}.}
Chang and Su~\cite{DBLP:conf/podc/ChangS22}
and Chang~\cite{DBLP:conf/podc/Chang23}
also gather messages at a vertex of maximum degree.
In the gathering algorithm of~\cite{DBLP:conf/podc/Chang23}, each vertex sends one
message per incident edge of the graph used for routing. The round
bound contains a factor of $1/\phi^2$, where $\phi$ is the
conductance of this graph.
Applying this algorithm to $G[U]$ would allow each vertex to
report all its incident edges. However, the conductance of
$G[U]$ can be small even when its edge expansion is large. For example, suppose that $G[U]$ consists of two cliques
of size $k$ joined by a perfect matching. Since every vertex has
degree $k$, every vertex of a set of size at most $k$ has a neighbor
outside the set. Thus, the edge expansion is at least $1$.
The conductance is the minimum, over all nontrivial cuts, of the
number of crossing edges divided by the smaller of the two sums
of degrees on the sides of the cut. The cut separating the
cliques gives an upper bound of $k/k^2=1/k$. Thus, the factor $1/\phi^2$ alone is at least $k^2$.

A single application of the algorithm of~\cite{DBLP:conf/podc/Chang23} to $H$ guarantees
delivery of $\deg_H(v)$ messages from each $v\ne z$. This can be
much smaller than the number $d_v$ of messages we need to send. In the same example, let $F_U$ consist of the perfect
matching and a spanning star in each clique, with the two centers
matched to each other. Choose one of the centers as $z$. Then
$H=F_U$, and each leaf has degree $2$ in $H$ and $k$ messages
to send. To see that $F_U$ has edge expansion at least $1$, observe
that any cut separating the centers crosses each of the $k$
edge-disjoint paths between them, one through each matching edge.
If the centers are on the same side, each vertex on the other
side contributes its edge to its center.

In our proof, Inequality~\eqref{cut} relates the number of
messages originating in $S$, determined by $G[U]$, to the
number of edges leaving $S$ in $H$.

\nolinenumbers
\bibliographystyle{plain}
\bibliography{citations}

\end{document}